\documentclass[twocolumn, tighten, twocolappendix]{aastex7}

\shorttitle{\texttt{pop-cosmos}: all \mbox{KiDS} sources}
\shortauthors{Thorp et al.}

\usepackage{amsmath}	
\usepackage{bm}
\usepackage{booktabs}
\usepackage[normalem]{ulem}

\allowdisplaybreaks

\begin{document}

\title{\texttt{pop-cosmos}: Bayesian spectral energy distribution modeling for all \mbox{KiDS} weak-lensing sources}

\correspondingauthor{Stephen Thorp}
\email{stephen.thorp@ast.cam.ac.uk}
\correspondingauthor{Anik Halder}
\email{anik.halder@ast.cam.ac.uk}

\author[0009-0005-6323-0457]{Stephen Thorp}
\affiliation{Institute of Astronomy and Kavli Institute for Cosmology, University of Cambridge, Madingley Road, Cambridge CB3 0HA, UK}
\email{stephen.thorp@ast.cam.ac.uk}

\author[0000-0002-0352-9351]{Anik Halder}
\affiliation{Institute of Astronomy and Kavli Institute for Cosmology, University of Cambridge, Madingley Road, Cambridge CB3 0HA, UK}
\affiliation{Jesus College, Jesus Lane, Cambridge, CB5 8BL, UK}
\email{ah2425@cam.ac.uk}

\author[0000-0002-2519-584X]{Hiranya V.\ Peiris}
\affiliation{Institute of Astronomy and Kavli Institute for Cosmology, University of Cambridge, Madingley Road, Cambridge CB3 0HA, UK}
\affiliation{Cavendish Laboratory, Department of Physics, University of Cambridge, JJ Thomson Avenue, Cambridge, CB3 0HE, UK}
\affiliation{The Oskar Klein Centre, Department of Physics, Stockholm University, AlbaNova University Centre, SE 106 91 Stockholm, Sweden}
\email{hiranya.peiris@ast.cam.ac.uk}

\author[0009-0004-7935-2785]{Gurjeet Jagwani}
\affiliation{Institute of Astronomy and Kavli Institute for Cosmology, University of Cambridge, Madingley Road, Cambridge CB3 0HA, UK}
\affiliation{Research Computing Services, University of Cambridge, Roger Needham Building, 7 JJ Thomson Ave, Cambridge CB3 0RB, UK}
\email{gj329@cam.ac.uk}

\author[0000-0002-3962-9274]{Boris Leistedt}
\affiliation{Astrophysics Group, Imperial College London, Blackett Laboratory, Prince Consort Road, London, SW7 2AZ, UK}
\email{b.leistedt@imperial.ac.uk}

\author[0000-0002-0041-3783]{Daniel J.\ Mortlock}
\affiliation{Astrophysics Group, Imperial College London, Blackett Laboratory, Prince Consort Road, London, SW7 2AZ, UK}
\affiliation{Department of Mathematics, Imperial College London, London SW7 2AZ, UK}
\email{d.mortlock@imperial.ac.uk}

\author[0000-0003-1943-723X]{Sinan Deger}
\affiliation{Institute of Astronomy and Kavli Institute for Cosmology, University of Cambridge, Madingley Road, Cambridge CB3 0HA, UK}
\email{sd2062@cam.ac.uk}

\author[0000-0002-7288-6627]{Madalina N.\ Tudorache}
\affiliation{Institute of Astronomy and Kavli Institute for Cosmology, University of Cambridge, Madingley Road, Cambridge CB3 0HA, UK}
\email{mnt26@cam.ac.uk}

\author[0009-0005-5575-1121]{Benedict Van den Bussche}
\affiliation{Institute of Astronomy and Kavli Institute for Cosmology, University of Cambridge, Madingley Road, Cambridge CB3 0HA, UK}
\email{bv322@cam.ac.uk}

\author[0000-0001-7363-7932]{Angus H.\ Wright}
\affiliation{Ruhr University Bochum, Faculty of Physics and Astronomy, Astronomical Institute (AIRUB), German Centre for Cosmological Lensing, 44780 Bochum, Germany}
\email{awright@astro.ruhr-uni-bochum.de}

\author[0000-0002-3827-0175]{Konrad Kuijken}
\affiliation{Leiden Observatory, Leiden University, PO Box 9513, 2300 RA Leiden, The Netherlands}
\email{kuijken@strw.leidenuniv.nl}



\begin{abstract}
\noindent
We present Bayesian spectral energy distribution (SED) fits, with joint posteriors over redshift and stellar population synthesis (SPS) parameters, for the full weak lensing source catalogs from the Kilo Degree Survey (\mbox{KiDS})---$21{,}205{,}873$ sources from \mbox{KiDS}-1000, and $40{,}894{,}394$ sources from the final \mbox{KiDS}-Legacy sample. To our knowledge, this represents the largest analysis of its kind: $\sim 15\times$ our previous \mbox{KiDS}-1000 analysis and $\sim\!260\times$ the closest prior work. We use a $16$-parameter SPS model with similar parametrization to \texttt{Prospector}-$\alpha$, with the \texttt{pop-cosmos} generative model as a prior, fit to the $ugriZYJHK_s$ \mbox{KiDS}--VIKING photometry. Inference at this scale is made feasible using the \texttt{speculator} neural emulator for SPS in combination with a batched affine-invariant ensemble MCMC sampler (\texttt{affine}), with an end-to-end throughput of $3.9$--$14.4$ GPU-sec per galaxy across three generations of hardware. Compared to DESI DR1 spectroscopic redshifts for $671{,}774$ \mbox{KiDS}-Legacy sources, our posterior median redshifts show small overall scatter ($\sigma_\text{MAD}=0.051$; $\sim\!1.3\times$ smaller than BPZ), are unbiased at the percent level (1.5\% overall; 0.1\% for BGS, 2.4\% for LRGs, 1\% for ELGs), and have an extremely low catastrophic outlier rate (2.9\% for BGS, 0.8\% for LRGs, 15.6\% for ELGs). For BGS and LRGs, these outlier rates represent respectively a $\sim\!4\times$ and $\sim\!11\times$ reduction compared to BPZ.  This work paves the way to downstream applications: intrinsic-alignment-mitigated weak lensing source selection, studies of mass assembly in the $z\lesssim2$ Universe, and the training of foundation models.
\end{abstract}

\keywords{\uat{Galaxy evolution}{594}; \uat{Galaxy photometry}{611}; \uat{Redshift surveys}{1378}; \uat{Astronomy data modeling}{1859}; \uat{Astrostatistics}{1882}; \uat{Spectral energy distribution}{2129}}


\section{Introduction}
Weak lensing surveys observe thousands of square degrees of sky in an effort to measure the distortion of background source galaxies by foreground large-scale structure. While the primary aim of such surveys is cosmological inference, they offer a unique opportunity for studying galaxies at depth over huge areas without the limitations of sample variance that afflict smaller pencil-beam surveys. Of the Stage III weak lensing surveys, the Kilo-Degree Survey (\mbox{KiDS}; \citealp{dejong13}) is uniquely suited to this goal thanks to its synergy with the VISTA Kilo-degree Infrared Galaxy survey (VIKING; \citealp{edge13}). The combination of the \mbox{KiDS} and VIKING imaging (since \citealp{wright19}) provides an optical--NIR photometric dataset covering 1006~deg$^2$ in Data Release 4 \citep[DR4;][]{kuijken19}, and 1347~deg$^2$ in Data Release 5 \citep[DR5;][]{wright24, wright25b}. These data releases have been used, respectively, to produce the \mbox{KiDS}-1000 and \mbox{KiDS}-Legacy weak lensing source catalogs of $\sim\!21$~million and $\sim\!41$~million galaxies with $ugriZYJHK_s$ photometry.

The gold standard for detailed spectral energy distribution (SED) modeling of galaxies is stellar population synthesis (SPS; for a review see \citealp{conroy13}), with Bayesian posterior sampling used to obtain SPS parameter constraints for each galaxy \citep[e.g.][]{acquaviva11, han14, chevallard16, leja17, carnall18, robotham20, johnson21, wang23}. However, scaling these approaches has remained enormously challenging due to the computational cost of generating new SED models on-the-fly while sampling high-dimensional posteriors over SPS parameters \citep[e.g.][]{leja19, leja20, leja22}. As a result, the properties of galaxies in large surveys are typically analyzed using computationally cheaper template-fitting codes such as \texttt{LePhare} \citep{arnouts99, ilbert06, ilbert09} and \texttt{EAZY} \citep{brammer08}; these identify a single best-fitting model or likelihood-weighted set of models from a small precomputed bank of templates, rather than full joint posteriors over a continuous space of physical parameters and redshift. 

Recent advances such as neural emulators \citep[e.g.][]{alsing20, kwon23, matthews23, tortorelli26}, GPU-native SPS codes \citep[e.g.][]{hearin23, zacharegkas25, stoffers26}, and simulation-based inference \citep[SBI; e.g.][]{wang23_sbi, harvey26} have the potential to make larger-scale analyses possible without sacrificing Bayesian principles. However, these remain rare. The largest prior work in scale is the DESI Probabilistic Value-Added catalog \citep[PROVABGS;][]{hahn24}, which presents SPS parameter posteriors for the DESI BGS One-Percent Survey \citep{adame24_sv} consisting of $238{,}516$ galaxies. That analysis also uses an SPS emulator \citep{kwon23} derived from \texttt{speculator} \citep{alsing20}, in conjunction with an MCMC sampler. Amortized neural posterior estimation has been applied by \citet{hahn22} to the same SED model \citep{hahn23}, yielding Bayesian parameter estimates for $33{,}884$ galaxies from the NASA--Sloan Atlas \citep{aihara11, blanton11}. Nested-sampling based SED modeling with Flexible Stellar Population Synthesis \citep[\texttt{FSPS};][]{conroy09, conroy10a, conroy10b} and \texttt{Prospector} \citep{johnson21} has been scaled to $58{,}461$ galaxies from 3D-HST \citep{skelton14} and $48{,}443$ galaxies from COSMOS2015 \citep{laigle16}  by \citet{leja19, leja20, leja22}.

Larger galaxy studies have been carried out, but only by sacrificing or approximating full Bayesian posterior sampling of source properties\footnote{An exception are stellar SED modeling studies, having some ingredients in common with our work (e.g.\ spectral libraries and grids of isochrones), but with fewer parameters (typically $\sim\!4$--6) per source and simpler priors. For example, \citet{andrae23} apply an MCMC-based analysis of $\sim\!471$~million \textit{Gaia} stars, while \citet{zucker25} use a hybrid Bayesian pipeline \citep{speagle25} to infer dust reddening and distances to $\sim\!700$~million stars.}. For DESI DR1 ($\sim\!17$~million galaxies; \citealp{abdul25}) and \textit{Euclid} Quick Data Release 1 (Q1; $\sim\!30$~million galaxies; \citealp{aussel26}), pseudo-Bayesian estimates of physical properties were produced by \citet{siudek24} and \citet{tucci26} based on likelihood or $\chi^2$ weighted searches over template banks, respectively from the \texttt{CIGALE} \citep{boquien19} and \texttt{BAGPIPES} \citep{carnall18} SED models. A larger catalog of physical parameter point estimates \citep{wei26} has been presented for $\sim\!547$~million galaxies from the DESI Legacy Imaging Surveys \citep{dey19} DR10. This uses a neural network trained on a catalog of spectroscopic parameter estimates made for SDSS \citep{kauffmann03, brinchmann04}, but yields only parameter estimates, with no way of obtaining the best fitting SED for each galaxy.

In our previous work \citep{thorp24, thorp25b}, we showed that a neural emulator for SPS \citep{alsing20} could be combined with a generative prior for the physical properties of the galaxy population \citep[\texttt{pop-cosmos};][]{alsing24, thorp25b} to achieve robust parameter inference in seconds on GPUs using a hardware-optimized MCMC algorithm (\texttt{affine}). In \citet{halder26} we performed Bayesian SED modeling for a representative 20\% subsample ($\sim\!4$~million galaxies) of the \mbox{KiDS}-1000 weak lensing catalog \citep{kuijken19, giblin21}, and demonstrating how such results can be used to select tailored galaxy subsamples for cosmology.

Here, we apply Bayesian SED modelling with a \texttt{Prospector}-$\alpha$-like SPS model to a volume of galaxies that has only previously been reached by more approximate methods. We expand the analysis of \citet{halder26} by an order of magnitude, processing the remainder of the $\sim\!2.1\times10^7$ \mbox{KiDS}-1000 galaxies, and the full set of $\sim\!4.3\times10^7$ galaxies in the \mbox{KiDS}-Legacy catalog \citep{wright24, wright25b}. This leads to the largest compilation of SPS parameter posteriors ever assembled---a factor of $\sim\!15\times$ increase from \citet{halder26}, $\sim\!150\times$ larger than \citet{thorp24, thorp25b}, and $\sim\!260\times$ greater than the closest prior independent work \citep{hahn24}. This paper introduces our methodology and characterizes our results. Section~\ref{sec:data} introduces \mbox{KiDS}-Legacy, and Section~\ref{sec:methods} our analysis pipeline. We validate our redshift posteriors and examine how our parameter constraints vary as a function of $r$-band magnitude in Section~\ref{sec:results}. Some concluding remarks discussing the applications of our catalog are given in Section~\ref{sec:conclusions}.

\section{Data}
\label{sec:data}

In Section \ref{sec:kids-1000} and Section \ref{sec:kids-legacy}, respectively, we describe the KiDS-1000 and KiDS-Legacy weak lensing source catalogs. Section \ref{sec:desi} describes our cross-match between these catalogs and the DESI DR1 spectroscopic redshift catalog.

\subsection{\mbox{KiDS}-1000}
\label{sec:kids-1000}
We use the full \mbox{KiDS}-1000 source catalog of $21{,}205{,}873$ galaxies \citep{kuijken19, wright20, hildebrandt21, giblin21}, $20\%$ of which we processed in \citet{halder26}. This gold sample was used in a series of cosmological analyses \citep{asgari21, heymans21, troster21, joachimi21, li23_shear} and includes galaxies with BPZ \citep{benitez00, raichoor14} photometric redshifts in the range $0.1<z_B\leq1.2$. Detection uses \texttt{Source Extractor} \citep{bertin96} and is based on the Kron-like \texttt{AUTO} magnitude. Each source has 9-band \texttt{GAaP} \citep{kuijken08} photometry in $ugri$ from VST's OmegaCAM imager \citep{kuijken02, kuijken11} and $ZYJHK_s$ from VISTA's VIRCAM, taken from the \mbox{KiDS} \citep{dejong13} and VIKING \citep{edge13} programs, respectively. We correct the \texttt{GAaP} fluxes for Galactic extinction using the terms provided by the \mbox{KiDS} team (based on \citealp{schlegel98, schlafly11}), and apply an aperture correction to estimate total flux based on the difference of $r_\texttt{AUTO}-r_\texttt{GAaP}$ (see \citealp{wright19, kuijken19, halder26}).

\begin{figure}
    \centering
    \includegraphics[width=\linewidth]{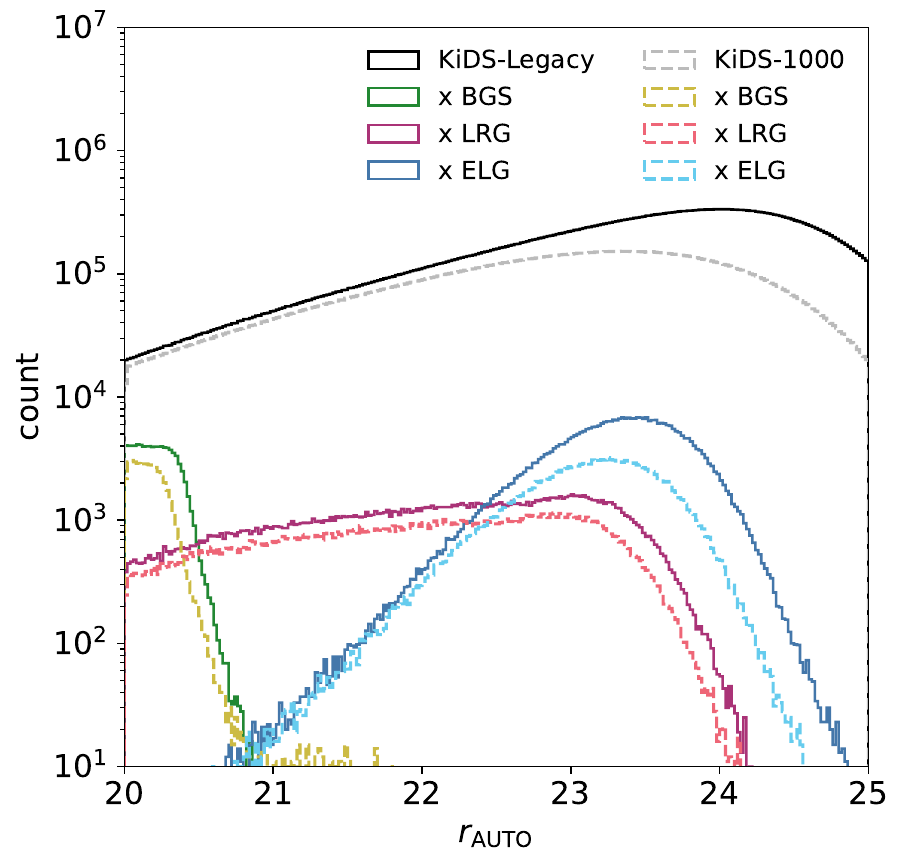}
    \caption{Comparison between the \texttt{AUTO} $r$-band magnitudes of the full \mbox{KiDS} catalogs (black and gray histograms), and the subsets with counterparts in our DESI cross-match (colored histograms).}
    \label{fig:r}
\end{figure}

\subsection{\mbox{KiDS}-Legacy}
\label{sec:kids-legacy}
We make use of the publicly available \mbox{KiDS}-Legacy weak lensing source catalog, consisting of 40{,}894{,}394 galaxies \citep{wright24, wright25b}. This sample is the Gold Sample used in the \mbox{KiDS}-Legacy cosmological analysis, including all galaxies with reliable shape measurement, BPZ photometric redshift in the range $0.1<z_B\leq2.0$, and \texttt{AUTO} magnitude in the range $20<r_\texttt{AUTO}<25$. Each source has 10-band \texttt{GAaP} photometry in $ugri_1i_2ZYJHK_s$, where $i_1$ and $i_2$ correspond to two effectively independent runs of OmegaCAM $i$-band imaging produced by the \mbox{KiDS} team \citep[see][]{wright24}. We perform aperture and extinction corrections as for \mbox{KiDS}-1000.

In addition to the core \mbox{KiDS}-Legacy weak lensing catalog, we select a further sample of $2{,}451{,}935$ galaxies from the wider \mbox{KiDS} DR5 catalog \citep{wright24}. This sample consists of galaxies that passed all cuts to reach the ``full Legacy sample'' defined in \citet{wright24}, but which were not selected for the weak lensing catalog due to their BPZ redshift estimate ($z_B\leq0.1$ or $z_B>2.0$; 689,564 galaxies) or astrometric masking ($1{,}762{,}371$ galaxies).

The $r_\texttt{AUTO}$ distribution of \mbox{KiDS}-1000 and \mbox{KiDS}-Legacy galaxies is shown in Figure~\ref{fig:r}.  This shows that the number counts rise geometrically until $r_\texttt{AUTO}\approx23.5$, suggesting a high degree of completeness below this level. The increase in numbers between the \mbox{KiDS}-Legacy and \mbox{KiDS}-1000 source catalogs is primarily driven by fainter galaxies ($r_\texttt{AUTO}\gtrsim23$) and the wider range of BPZ redshifts included. All \mbox{KiDS}-Legacy galaxies have stellar mass and star formation rate (SFR) estimates from \texttt{LePhare} \citep{arnouts99, ilbert06, ilbert09}.

\subsection{DESI}
\label{sec:desi}
To build a redshift validation set, we perform a positional cross-match (based on a search radius of $0.5$~arcsec, taking the nearest matched source in RA and Dec) between the \mbox{KiDS}-1000 and \mbox{KiDS}-Legacy catalogs, and the spectroscopic redshift catalog of DESI DR1 \citep{abdul25}. For the \mbox{KiDS}-Legacy gold sample, we find $671{,}774$ cross-matches, comprising 84,290 galaxies from the Bright Galaxy Survey \citep[BGS;][]{hahn23_bgs}, 194,741 luminous red galaxies \citep[LRGs;][]{zhou23}, and $392{,}743$ emission line galaxies \citep[ELGs;][]{raichoor23}. Of the additional galaxies that fail BPZ or astrometric cuts, 37,239 galaxies have a DESI crossmatch. In \mbox{KiDS}-1000, there are 368,807 galaxies with a DESI crossmatch---46,724 from BGS, 138,805 LRGs, and 183,278 ELGs---of which the BGS and LRG components were previously included in the \citet{halder26} results.

We compare the spectroscopic cross-match samples to the full \mbox{KiDS} catalogs in Figure \ref{fig:r}, which shows the distributions of $r_\texttt{AUTO}$ magnitudes (the \mbox{KiDS} detection band). As expected, the majority of BGS galaxies have $r_\texttt{AUTO}<20.5$, with a small tail beyond this corresponding to galaxies that passed the BGS $r$-band cut in DESI Legacy Survey imaging \citep{dey19}, but fail it in \mbox{KiDS} imaging. The number counts of LRGs rise very gradually until $r_\texttt{AUTO}\approx23$, before declining almost entirely by $r_\texttt{AUTO}\approx24$. The majority of \mbox{KiDS}-Legacy ELGs ($98.4\%$) are fainter than $r_\texttt{AUTO}\approx22$, and are sharply peaked around $r_\texttt{AUTO}\approx23.5$.

\section{Methods}
\label{sec:methods}
Our Bayesian inference pipeline uses the same core workflow and ingredients as in \citet{thorp24, thorp25b} and \citet{halder26}. For each galaxy we infer 16 SPS parameters (including redshift), $\bm{\vartheta}$, which are similar to those used by \texttt{Prospector}-$\alpha$ \citep{leja17, leja18, leja19_sfh, leja19} but customised as described in \citet{alsing24}. We sample the posterior distribution
\begin{equation}  
p(\bm{\vartheta}|\hat{\bm{f}})\propto p(\bm{\vartheta})\prod_{b}p(\hat{f}_b|\bm{\vartheta}),
\end{equation}
where $\hat{\bm{f}}=(\hat{f}_u,\dots,\hat{f}_{K_s})$ are the measured aperture- and extinction-corrected fluxes in bands $(u,g,r,i_{(1,2)},Z,Y,J,H,K_s)$, indexed by $b$. For \mbox{KiDS}-1000 there is a single $i$-band measurement, while for \mbox{KiDS}-Legacy there are two $i$-band observations, denoted $i_1$ and $i_2$.

\begin{figure}
    \centering
    \includegraphics[width=\linewidth]{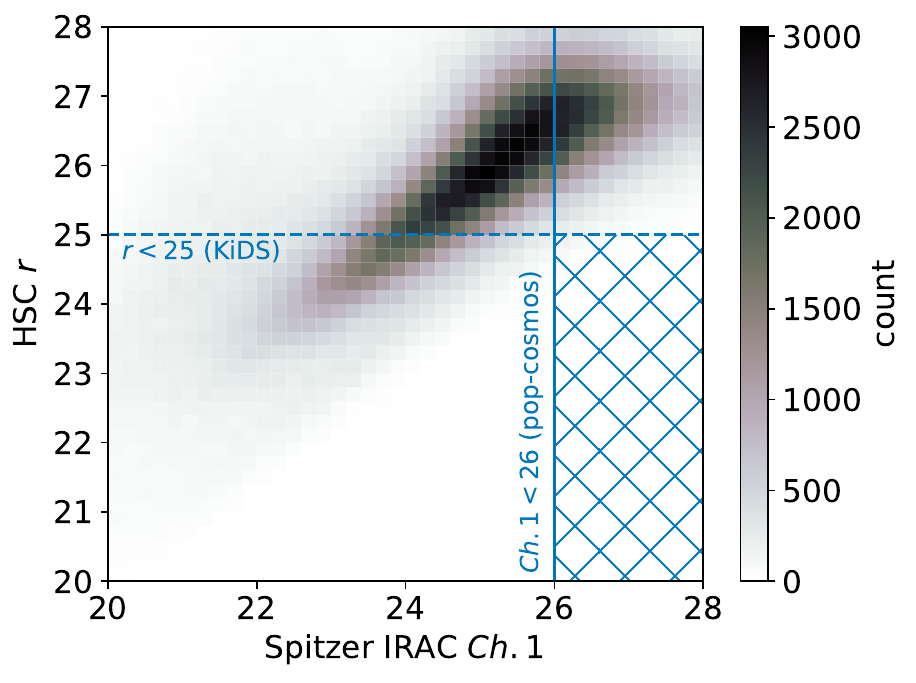}
    \caption{Comparison of HSC $r$-band and IRAC $\textit{Ch.\,1}$ magnitudes in the COSMOS2020 catalog \citep{weaver22}. The $\textit{Ch.\,1}<26$ selection defining the \texttt{pop-cosmos} training sample is shown as a vertical line. The $r<25$ selection defining \mbox{KiDS}-Legacy is shown as a horizontal line. The hatched region indicates galaxies that would pass an $r<25$ selection but fail a $\textit{Ch.\,1}<26$ selection. The fraction of $r<25$ galaxies included in a $\textit{Ch.\,1}<26$ selection is $95.8\%$.}
    \label{fig:r_vs_Ch1}
\end{figure}

Our prior $p(\bm{\vartheta})$ over SPS parameters is the \texttt{pop-cosmos} generative model \citep{alsing24, thorp25b}---a score-based diffusion model \citep{song21} whose probability density is evaluated by solving a neural ordinary differential equation (ODE; \citealp{chen18, grathwohl18}). This prior has been calibrated on deep UV--optical--IR data from the Cosmic Evolution Survey \citep[COSMOS;][]{scoville07} COSMOS2020 catalog \citep{weaver22}. It has been extensively validated both as a predictive model \citep{alsing24, thorp25a, thorp25b, deger25, leistedt26, vandenbussche26} and a Bayesian prior \citep{thorp24, thorp25b, halder26, tudorache26}. The COSMOS2020 training data selected with \textit{Spitzer} IRAC $\textit{Ch.\,1}<26$ is representative of a large part of the galaxy population at $z<6$, encompassing the majority of galaxies that would pass an $r<25$ selection \citep{thorp25b, leistedt26}. We test this assumption using the COSMOS2020 data in Figure~\ref{fig:r_vs_Ch1}, which shows that 95.8\% of galaxies satisfying the KiDS-Legacy selection would be in the COSMOS2020 catalog used to train \texttt{pop-cosmos}.

For each band $b$ our photometric likelihood $p(\hat{f}_b|\bm{\vartheta})$ is a scaled and translated Student-$t$ distribution with 2 degrees of freedom \citep{leistedt23}, and is identical to that used by \citet{halder26}. The location parameter is the model flux $f_b(\bm{\vartheta})$ generated using the \texttt{Speculator} photometry emulator \citep{alsing20}, trained to reproduce the output of \texttt{FSPS}\footnote{Our underlying \texttt{FSPS} models are based on the MESA Isochrones and Stellar Tracks \citep[MIST;][]{dotter16, choi16}, with empirical stellar templates from MILES \citep{sanchez06, falcon11}.} \citep{conroy09, conroy10a, conroy10b} and \texttt{Prospector} \citep{johnson21}, with additional corrections \citep{leistedt23, thorp25b} to the default \texttt{CLOUDY} emission line strengths \citep{ferland13, byler17}. The scale parameter of the Student-$t$ distribution includes the photometric uncertainty reported by \mbox{KiDS} and emission line variance contributions \citep{leistedt23, thorp25b}.

We sample the posterior for each galaxy using \texttt{affine}, a GPU-based \texttt{PyTorch} implementation of the affine-invariant ensemble sampling algorithm \citep{goodman10} that uses two parallel ensembles of walkers to enable vectorized posterior evaluation on an individual galaxy level \citep{foreman13}, and batched posterior evaluation across multiple simultaneous sampling runs for vectorization over many galaxies. For each galaxy we use two parallel ensembles of 256 walkers, which we run for 2500 iterations per walker, with the chains initialized in a Gaussian ball centered on a maximum a posteriori (MAP) estimate of $\bm{\vartheta}$ obtained using the \texttt{Adam} optimizer \citep{kingma14}. We discard the first 2000 steps as burn-in, and thin the chains by a factor of 100 to yield $2560$ effectively independent posterior samples per galaxy. As well as vectorizing the posterior evaluation over the walkers in an ensemble, we further vectorize over batches of 1000 galaxies. In this way 256,000 calls to the posterior probability function are made simultaneously, saturating GPU performance \citep[see Appendix \ref{sec:bench} and][]{thorp24}. The prior probability density for the \texttt{pop-cosmos} diffusion model is evaluated using a \citet{dormand80} ODE solver \citep{chen18} with absolute and relative error tolerance set to $10^{-3}$. 

For \mbox{KiDS}-Legacy, we perform initial runs of 1250 iterations on the LEONARDO pre-exascale supercomputer \citep{turisini24} using 64GB NVIDIA Ampere A100 GPUs (throughput $\sim\!7.2$~GPU-sec per galaxy), followed by extension runs of 1250 further iterations on Isambard-AI \citep{mcintosh24} using 96GB NVIDIA Hopper H100 GPUs within GH200 nodes (an additional $\sim\!4.1$~GPU-sec per galaxy). Our runs for the 2,451,935 DR5 galaxies not in the \mbox{KiDS}-Legacy weak-lensing catalog are carried out using the Zenith supercomputer with 288 GiB AMD MI355X GPUs, with an effective throughput of $3.9$~GPU-sec per galaxy ($\sim\!3.7\times$ faster than A100, and $\sim\!2.2\times$ faster than H100). For \mbox{KiDS}-1000, we perform all of our runs on Isambard-AI, with an effective throughput of $\sim\!8.2$~GPU-sec per galaxy for 2500 iterations. Our \mbox{KiDS}-1000 processing utilizes an agentic workflow, with the batching, submission, and monitoring of runs all handled autonomously by Claude Code (see \nameref{sec:ai}). 

\begin{figure}
    \centering
    \includegraphics[width=\linewidth]{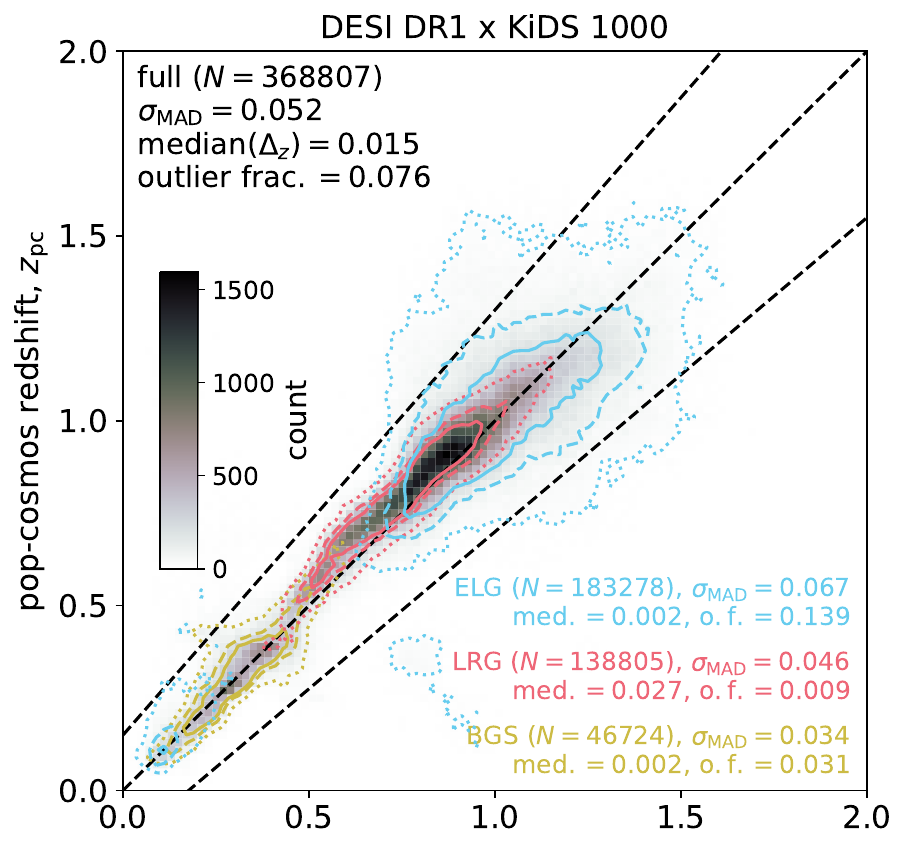}
    \includegraphics[width=\linewidth]{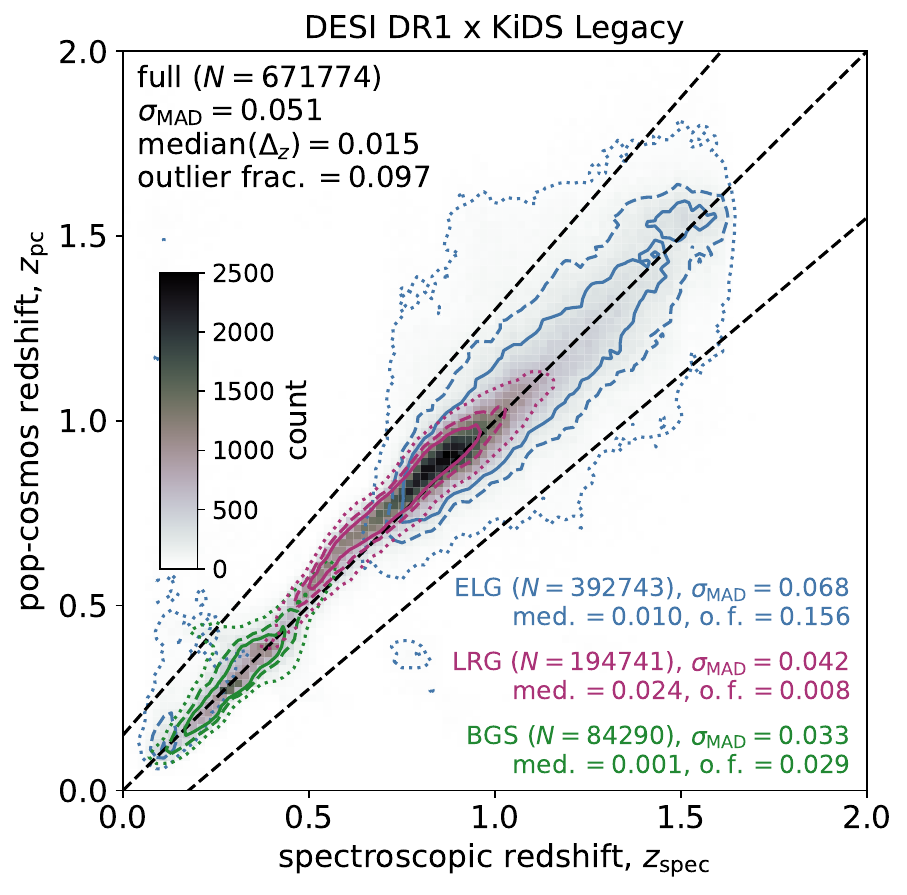}
    \caption{2D histograms comparing \texttt{pop-cosmos} photometric redshift $z_\text{pc}$ (posterior median) to DESI DR1 spectroscopic redshift $z_\text{spec}$ for all \mbox{KiDS}-1000 (top) and \mbox{KiDS}-Legacy (bottom) sources with a crossmatch. Metrics are reported for the full cross-match (upper left of panels), and broken down by DESI target type (lower right of panels). Colored (dotted, dashed, solid) contours enclose $\sim\!(90,70,50)\%$ of galaxies within each subsample. Dashed black lines indicate $z_\texttt{pc}=z_\text{spec}$ and $|\Delta_z|=0.15$.}
    \label{fig:specz_vs_photoz}
\end{figure}

\begin{figure*}
    \centering
    \includegraphics[width=\linewidth]{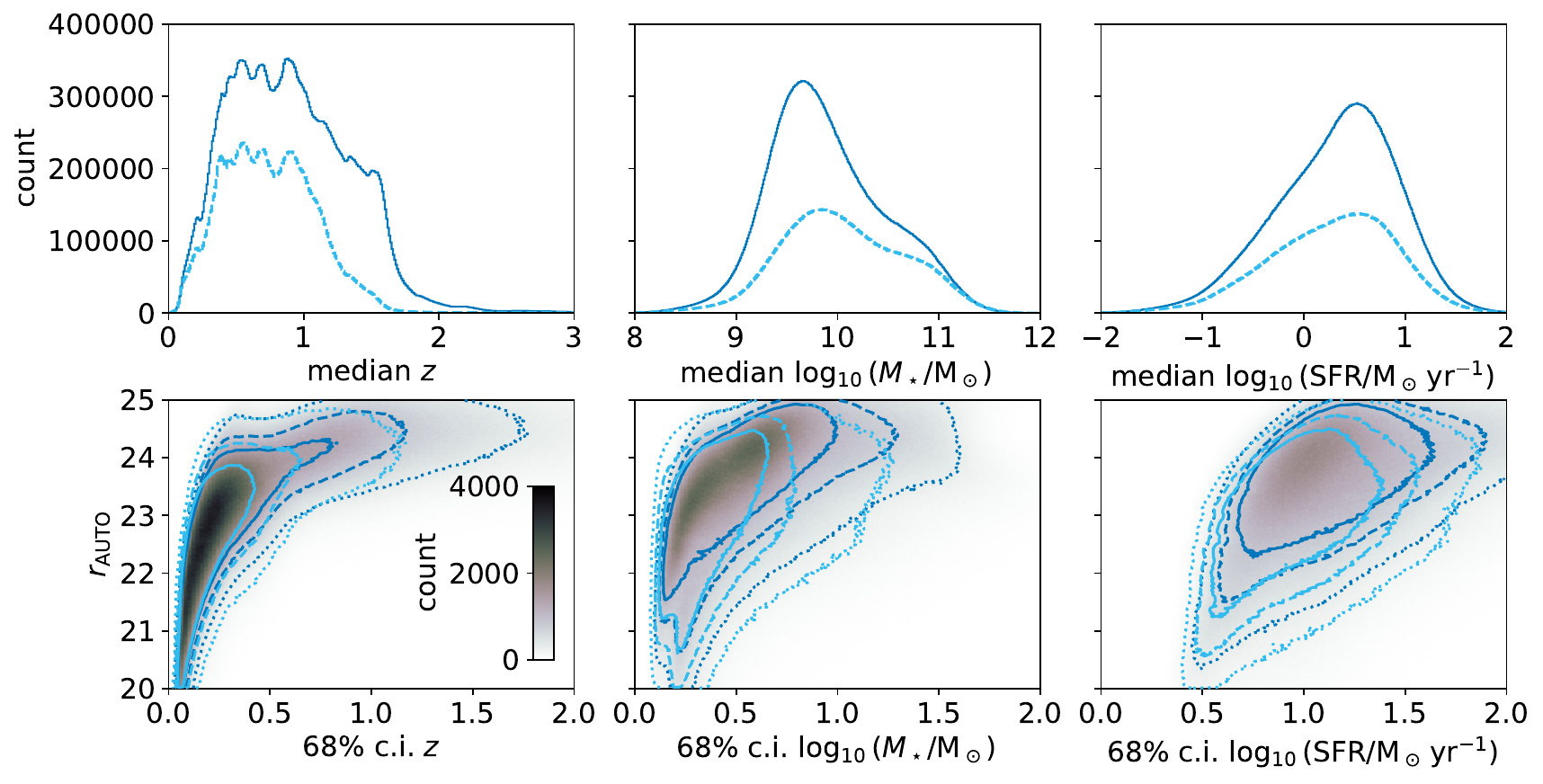}
    \caption{Distributions of posterior summary statistics for redshift (left), stellar mass (center), and star formation rate (SFR; right). The upper row shows the distribution of posterior medians for \mbox{KiDS}-Legacy (solid, blue) and \mbox{KiDS}-1000 (dashed, cyan). The lower row shows the distribution of 68\% credible interval (c.i.) widths as a function of $r_\texttt{AUTO}$. Credible interval widths are computed as the difference between the 84th and 16th percentiles of the posterior. The colored density plot shows \mbox{KiDS}-Legacy; overlaid (dotted, dashed, solid) contours enclose $\sim\!(90,70,50)\%$ of galaxies in \mbox{KiDS}-Legacy (blue) and \mbox{KiDS}-1000 (cyan).}
    \label{fig:posterior_statistics}
\end{figure*}

\section{Results}
\label{sec:results}
Having processed the KiDS catalogs, we validate the quality of our redshift estimates using the DESI DR1 crossmatch, quantify the typical parameter uncertainties, and finally investigate the numbers of confidently star-forming/quiescent galaxies in KiDS-Legacy. As in \citet{halder26}, we assess our redshift inference by comparing the posterior median $z$ for each galaxy in our \mbox{KiDS}-1000 and \mbox{KiDS}-Legacy crossmatch samples to the reported spectroscopic redshift from DESI DR1. We compute standard summary statistics---$\text{median}(\Delta_z)$, $\sigma_\text{MAD}=1.48\times\text{median}(|\Delta_z|)$, and outlier rate \citep[e.g.][]{tanaka15, schmidt20, leistedt23}---for each sub sample in terms of the variable $\Delta_z=(z_\texttt{pc}-z_\text{spec})/(1+z_\text{spec})$. We show in the upper panel of Figure \ref{fig:specz_vs_photoz} the \mbox{KiDS}-1000 results, including the ELG component of the crossmatch which was not presented in \citet{halder26}. In the lower panel, we show the \mbox{KiDS}-Legacy results.

For the magnitude-limited BGS galaxies ($r_\texttt{AUTO}\lesssim20.5$) with a \mbox{KiDS}-Legacy counterpart, we find our redshift estimates to be unbiased at the $0.1\%$ level, with a low scatter and outlier rate (defined as the number of galaxies with $|\Delta_z|>0.15$). For LRG galaxies we find that our posterior medians are a very high precision redshift estimator with extremely low outlier rate of just $0.8\%$. We see a similar small tendency toward systematic overestimation as \citet{halder26}, with $\text{median}(\Delta_z)=0.024$---likely arising from missing flux in the Kron-like magnitudes used for aperture correction \citep[see section 4.1 and appendix C of][]{halder26}. The \mbox{KiDS} BPZ redshifts estimated using the 10-band \texttt{GAaP} photometry show a comparable bias, $\text{median}(\Delta_z)=0.023$. We show for the first time results on the ELG galaxies in our DESI cross-match---for both \mbox{KiDS}-1000 and \mbox{KiDS}-Legacy---finding our redshift estimates to be unbiased at the $1\%$ level, but with a higher scatter ($\sigma_\text{MAD}\approx0.07$) and outlier rate ($13.9\%$ for \mbox{KiDS}-1000, $15.6\%$ for \mbox{KiDS}-Legacy) owing to these galaxies being photometrically faint (see Figure \ref{fig:r}). Our point estimation performance compares favorably to the \mbox{KiDS} BPZ redshifts for all galaxy classes---for BGS \texttt{pop-cosmos} improves upon BPZ by a factor of $\sim\!2\times$ in $\sigma_\text{MAD}$, $\sim\!24\times$ in bias, and $\sim\!4\times$ in outlier rate; for LRGs the bias is comparable between the two methods, but \texttt{pop-cosmos} has an $11\times$ smaller outlier rate. Appendix \ref{sec:bpz} shows an equivalent to Figure \ref{fig:specz_vs_photoz} for BPZ and tabulates all redshift metrics for \texttt{pop-cosmos} and BPZ.

In Figure~\ref{fig:posterior_statistics}, we examine the posteriors for the full \mbox{KiDS}-Legacy and \mbox{KiDS}-1000 photometric catalogs. We show histograms of the posterior median estimates of redshift, $\log_{10}(M_\star^\texttt{pc}/\mathrm{M}_\odot)$, and $\log_{10}(\mathrm{SFR}^\texttt{pc}/\mathrm{M}_\odot\,\mathrm{yr}^{-1})$ for the full sample. We also show the width of the 68 posterior credible intervals on these parameters as a function of $r_\texttt{AUTO}$. A comparison of our posterior medians to the KiDS-Legacy \texttt{LePhare} results is included in Appendix \ref{sec:lephare}.

The majority of \mbox{KiDS}-Legacy galaxies have a posterior median redshift between 0.1 and 2.0, reflecting the BPZ cut imposed on the catalog. We find 622,134 galaxies ($\sim\!1.5\%$ of the catalog) with a median redshift outside this range---i.e.\ 1.5\% of galaxies have $>50\%$ posterior probability of falling outside the target redshift interval\footnote{For \mbox{KiDS}-1000, however, we find $2{,}069{,}624$ galaxies with posterior median $z\leq0.1$ or $z>1.2$ ($\sim\!9.8\%$ of the catalog).}. For 54.4\% of the full \mbox{KiDS}-Legacy catalog ($74.9\%$ of \mbox{KiDS}-1000), the redshift uncertainty (68\% c.i.) is below 0.5. Of the KiDS-Legacy galaxies with a larger uncertainty, the majority ($95.6\%$) have $r_\texttt{AUTO}>23$. For the brightest galaxies ($r_\texttt{AUTO}<21$), the median redshift uncertainty converges to below $\sim\!0.1$. 

For stellar mass, we find that the 68\% posterior c.i.\ on $\log_{10}(M_\star^\texttt{pc}/\mathrm{M}_\odot)$ is smaller than 0.5~dex (1.0~dex) for $41.1\%$ ($80.6\%$) of KiDS-Legacy galaxies and $59.7\%$ ($90.2\%$) of KiDS-1000 galaxies. For the KiDS-Legacy galaxies with $r_\texttt{AUTO}<23$, likely to be the most useful subsample for a flux-limited study of the stellar mass function, the median uncertainty on $\log_{10}(M_\star^\texttt{pc}/\mathrm{M}_\odot)$ is 0.36~dex. For the brightest galaxies with $r_\texttt{AUTO}<21$, this shrinks further to $0.26$~dex.

\begin{figure}
    \centering
    \includegraphics[width=\linewidth]{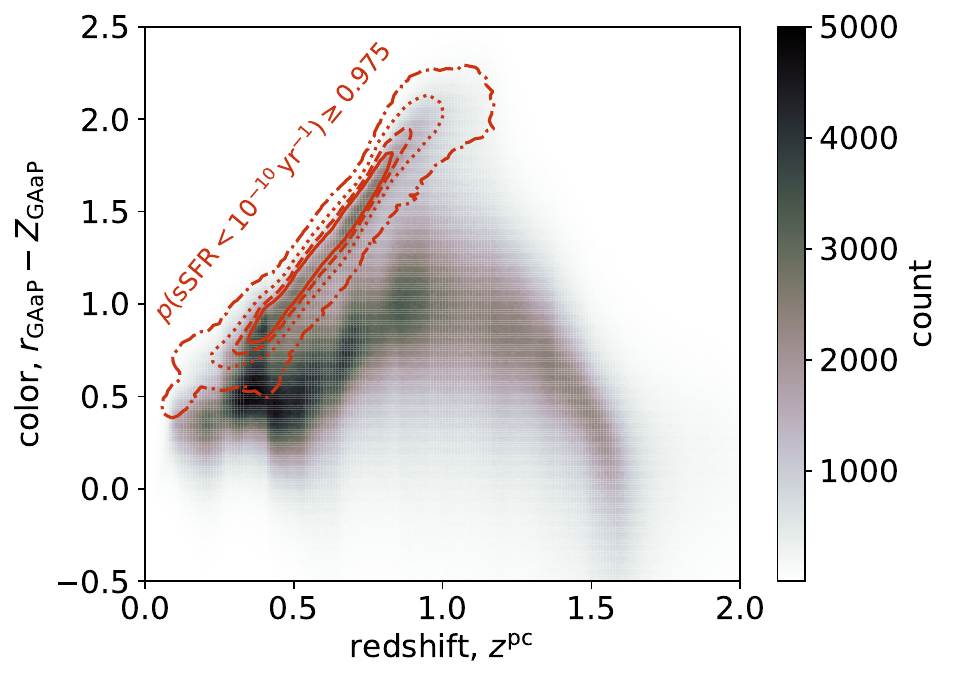}
    \caption{Color--redshift relation with KiDS \texttt{GAaP} $r-Z$ colors and \texttt{pop-cosmos} posterior median redshifts, $z^\texttt{pc}$. The shaded density shows the full KiDS-Legacy catalog. Overlaid (dot-dashed, dotted, dashed, solid) red contours enclose $\sim\!(99, 90, 70, 50)\%$ of galaxies with at least $97.5\%$ posterior probability of $\text{sSFR}^\texttt{pc}<10^{-10}\,\text{yr}^{-1}$. These form $2.8\%$ of the overall population.}
    \label{fig:rZ}
\end{figure}

For $\log_{10}(\mathrm{SFR}^\texttt{pc}/\mathrm{M}_\odot\,\mathrm{yr}^{-1})$, we find that the 68\% posterior c.i.\ is narrower than 1.0~dex for $34.4\%$ ($48.4\%$) of KiDS-Legacy (KiDS-1000) galaxies. For KiDS-Legacy galaxies with $r_\texttt{AUTO}<23\,(21)$, the median uncertainty is 0.92~dex (0.70~dex). For $\log_{10}(\mathrm{sSFR}^\texttt{pc}/\mathrm{yr}^{-1})$---used for defining star-forming/quiescent subsamples as in \citet{halder26}---the typical uncertainties are smaller: for the full KiDS-Legacy catalog, $r_\texttt{AUTO}<23$, and $r_\texttt{AUTO}<21$ samples the medians are respectively 0.88, 0.70, and 0.60~dex. We find that $75.4\%$ of galaxies in the full KiDS-Legacy catalog can be classified as star-forming ($\mathrm{sSFR}^\texttt{pc}>10^{-11}\,\text{yr}^{-1}$) with extremely high confidence ($\geq97.5\%$ posterior probability), with $0.1\%$ of the catalog having $\mathrm{sSFR}^\texttt{pc}<10^{-11}\,\text{yr}^{-1}$, or $2.8\%$ having $\mathrm{sSFR}^\texttt{pc}<10^{-10}\,\text{yr}^{-1}$ at the same confidence level. Figure \ref{fig:rZ} shows the \texttt{GAaP} $r-Z$ colors of KiDS-Legacy galaxies plotted against our posterior median redshifts \citep[c.f.][fig.\ 13]{halder26}{}, with contours enclosing the galaxies with $p(\text{sSFR}^\texttt{pc}<10^{-10}\,\text{yr}^{-1})\geq0.975$ overplotted. 

\section{Discussion and Conclusions}
\label{sec:conclusions}
We have presented the largest catalog of SPS parameter posteriors ever assembled, for $\sim\!41$~million galaxies from the KiDS-Legacy weak lensing source catalog \citep{wright24, wright25b}, and $\sim\!21$~million sources from the KiDS-1000 catalog \citep{kuijken19, wright20, hildebrandt21, giblin21}. This exceeds the scale our own prior work \citep{halder26} by a factor of $\sim\!15\times$, and the next-largest Bayesian analysis \citep{hahn24} by $\sim\!260\times$.

The effective end-to-end throughput per galaxy to run full MCMC chains (2500 steps, 512 walkers, 2560 effectively independent posterior samples after thinning and burn-in) comes to just 3.9 GPU-sec on the most performant hardware tested (AMD MI355X). The full set of runs conducted throughout this work total $\sim\!180{,}000$~GPU-hrs ($\sim\!82{,}000$~GPU-hrs on LEONARDO; $\sim\!95{,}000$~GPU-hrs on Isambard-AI; and $\sim\!3000$~GPU-hrs on Zenith). At 3.9~GPU-sec per galaxy, the cost to process a billion-galaxy catalog would be $\sim\!1.1$~million GPU-hrs; this falls within the scope of the largest scale projects that can be accommodated through, e.g., AIRR\footnote{\url{https://www.ukri.org/opportunity/airr-compute-opportunity-ai-open-access/}} or EuroHPC\footnote{\url{https://www.eurohpc-ju.europa.eu/eurohpc-ju-call-proposals-extreme-scale-access-mode_en}}.

We are making our inference results available to the community as a value-add catalog to the \mbox{KiDS}-1000 and \mbox{KiDS}-Legacy datasets. Access to full SPS parameter posteriors will enable principled source selection based on the inferred physical properties of galaxies. This can be used to define intrinsic-alignment mitigated samples of star-forming galaxies \citep{halder26} more cleanly than is possible using a standard color--redshift cut \citep[e.g.][]{mccullough24, siegel25} or template-based selection \citep{li21}. It will also open the path toward multi-tracer analyses that rely on the selection of samples with different levels of bias (e.g.\ star-forming/quiescent, high-/low-mass; \citealp{mergulhao22, barreira23, rubira25, hosseini26, padilla26}). Furthermore, the ability to rapidly sample joint posteriors on redshifts and physical properties enables novel cosmological probes such as ``dark siren'' estimates of the Hubble--Lema\^itre constant \citep[e.g.][]{gray20, gray23, gray26}.

Having robust redshift posteriors will make it possible to perform hierarchical Bayesian inference of tomographic redshift distributions \citep{leistedt16, malz22, autenrieth24}, offering a complementary route to forward-modeling approaches \citep[e.g.][]{alsing23, alsing24, moser24, fischbacher25, tortorelli25, leistedt26} or self-organizing map- (SOM-)based calibration using a spectroscopic reference sample \citep{masters15, wright20, wright25a}. In future work we will use our inference results to obtain principled probabilistic constraints on the \mbox{KiDS} stellar mass function using $\sim\!400\times$ more galaxies than has been possible previously \citep{leja20, hahn24} over an effective area $\sim\!1000\times$ larger than COSMOS, and $\sim\!7.5\times$ larger than the DESI BGS One-percent Survey. With full joint posteriors on stellar mass and redshift, we will be able to perform this inference for the first time using a photometric sample with correct marginalization over redshift uncertainties. Finally, we hope that the data products we are providing will prove useful for training foundation models \citep[e.g.][]{parker24, parker25}, which typically ingest\footnote{For example, \citet{parker24,parker25} use SPS parameter estimates from PROVABGS \citep{hahn23}---which have also been included in a major ``multimodal'' data compilation \citep{angeloudi24} for foundation model training---while \citep{siudek26} use stellar mass labels from \citet{siudek24}.} large numbers of galaxy property ``labels'' associated with photometry, images, or spectra of galaxies.

\section*{AI Disclosure}
\phantomsection
\label{sec:ai}
The MCMC runs on the full \mbox{KiDS}-1000 weak-lensing sample ($21{,}205{,}873$ galaxies) were executed with Claude Code (Anthropic). After the settings for the MCMC were decided by the authors, the runs themselves were carried out with a Claude Code agent preparing, submitting, and monitoring batched MCMC jobs through the \texttt{SLURM} workload manager. The galaxies were divided into 21210 batches of up to 1000 galaxies, run as 2127 GPU jobs. The agent applied automatic checks at each stage: before submission, each input data catalog was checked for missing columns, invalid flags, non-finite fluxes, and jobs were only submitted once all checks had passed. Furthermore, a record of all settings and of the checksums of the code, data and models used was kept, such that every set of MCMC chains could be traced to the exact procedure generating it. Any missing chain (e.g.~due to a job termination from exceeding the requested time limit or server failure) was resubmitted automatically by the agent. The 4-million-galaxy sample analyzed in \citet{halder26} is a random $\sim\!$20\% subset of the full sample; we compared and verified that the full run by the agent reproduced the population-level results presented in that paper.

\section*{Data Availability}
\noindent We make posterior summaries (percentiles of the posteriors on SPS parameters and derived quantities) available on Zenodo in HDF5 format. The KiDS-1000 results are provided as an update \citep[v2.0.0]{halder26_mcmc_1000} to the Zenodo record first published with \citet{halder26}; new DOI: \dataset[10.5281/zenodo.25055168]{https://doi.org/10.5281/zenodo.25055168}. The KiDS-Legacy results are provided as a new listing \citep[v1.0.0]{thorp26_mcmc_legacy} on Zenodo; DOI: \dataset[10.5281/zenodo.25056416]{https://doi.org/10.5281/zenodo.25056416}. We will provide MCMC samples for all galaxies upon publication.

\begin{contribution}
We outline the different contributions below using keywords based on the Contribution Roles Taxonomy (CRediT). %
\textbf{ST:} conceptualization; data curation; methodology; software; validation; visualization; writing -- original draft.
\textbf{AH:} conceptualization; data curation; methodology; software; validation; writing -- review \& editing. 
\textbf{HVP:} conceptualization; methodology; software; validation; funding acquisition; writing -- review \& editing.
\textbf{GJ:} software; visualization; writing -- review \& editing.
\textbf{BL:} methodology; validation.
\textbf{DJM:} methodology;  writing -- review \& editing.
\textbf{SD:} writing -- review \& editing.
\textbf{MNT:} writing -- review \& editing.
\textbf{BVdB:} writing -- review \& editing.
\textbf{AHW:} data curation; writing -- review.
\textbf{KK:} data curation; writing -- review.
\end{contribution}

\begin{acknowledgments}
We thank Justin Alsing for the initial development of \texttt{affine} and \texttt{speculator}, and for his many contributions to the framework used here. We also thank Joel Leja for his contributions to the development of \texttt{pop-cosmos}, and Ben Johnson for his work on \texttt{fsps}, \texttt{prospector}, and \texttt{sedpy}. We thank Andrew Cunningham, Aarna Garg, Joy Gong, and Tom Hardy for useful discussions. 

This work has been supported by funding from the European Research Council (ERC) under the European Union's Horizon 2020 research and innovation programmes (grant agreement no.\ 101018897 CosmicExplorer). We acknowledge the EuroHPC Joint Undertaking for awarding this project access to the EuroHPC supercomputer LEONARDO, hosted by CINECA (Italy) and the LEONARDO consortium, through an EuroHPC AI Factories Access call for Science and Collaborative EU Projects. The authors additionally acknowledge the use of resources provided by the Isambard-AI  provided by the National AI Research Resource (AIRR) through the AI for Science (AI4S) call, and Zenith provided through the University of Cambridge Early Access programme. The \mbox{KiDS}-1000 analysis in this work was supported in part by Anthropic's AI for Science program. This work has been enabled by support from the research project grant ‘Understanding the Dynamic Universe’ funded by the Knut and Alice Wallenberg Foundation under Dnr KAW 2018.0067. HVP was additionally supported by the G\"{o}ran Gustafsson Foundation for Research in Natural Sciences and Medicine. BL was supported by the Royal Society through a University Research Fellowship. AHW is supported by the Deutsches Zentrum f\"ur Luft- und Raumfahrt (DLR), under project 50QE2305, made possible by the Bundesministerium f\"ur Wirtschaft und Klimaschutz, and acknowledges funding from the German Science Foundation DFG, via the Collaborative Research Center SFB1491 ``Cosmic Interacting Matters -- From Source to Signal''.

The majority of analysis was performed on the supercomputer LEONARDO \citep{turisini24}, hosted by CINECA (Italy), and Isambard-AI \citep{mcintosh24} hosted by BriCS (UK). We have additionally made use of resources provided by the Cambridge Service for Data Driven Discovery (CSD3) operated by the University of Cambridge Research Computing Service (\url{www.csd3.cam.ac.uk}), provided by Dell EMC and Intel using Tier-2 funding from the Engineering and Physical Sciences Research Council (capital grant EP/T022159/1), and DiRAC funding from the Science and Technology Facilities Council (\url{www.dirac.ac.uk}). Isambard-AI is operated by the University of Bristol and is funded by the UK Government’s Department for Science, Innovation and Technology (DSIT) via UK Research and Innovation; and the Science and Technology Facilities Council (grant ST/AIRR/I-A-I/1023). We have made use of resources provided by the Zenith supercomputer, operated by the University of Cambridge and delivered in partnership with Dell Technologies and AMD. Zenith is funded by UK Research and Innovation (UKRI) under the UK AI Research Resource (AIRR; grant ST/Z000890/1), an initiative of the UK Government’s Department for Business, Innovation, Science, and Trade (BIST), and the National Compute Resource (NCR; grant UKRI4064) programmes.

\mbox{KiDS}-1000 and \mbox{KiDS}-Legacy are based on observations made with ESO Telescopes at the La Silla Paranal Observatory under programme IDs 177.A-3016, 177.A-3017, 177.A-3018 and 179.A-2004, data obtained from the ESO Science Archive Facility with DOI: \href{https://doi.org/10.18727/archive/37}{10.18727/archive/37}, and \href{https://doi.eso.org/10.18727/archive/59}{10.18727/archive/59}, and on data products produced by the \mbox{KiDS} consortium. The \mbox{KiDS} production team acknowledges support from: Deutsche Forschungsgemeinschaft, ERC, NOVA and NWO-M grants; Target; the University of Padova, and the University Federico II (Naples).

This study utilizes observations collected at the European Southern Observatory under ESO programme ID 179.A-2005 and 198.A-2003 and on data products produced by CALET and the Cambridge Astronomy Survey Unit on behalf of the UltraVISTA consortium.

This research used data obtained with the Dark Energy Spectroscopic Instrument (DESI). DESI construction and operations is managed by the Lawrence Berkeley National Laboratory. This material is based upon work supported by the U.S. Department of Energy, Office of Science, Office of High-Energy Physics, under Contract No. DE–AC02–05CH11231, and by the National Energy Research Scientific Computing Center, a DOE Office of Science User Facility under the same contract. Additional support for DESI was provided by the U.S. National Science Foundation (NSF), Division of Astronomical Sciences under Contract No. AST-0950945 to the NSF’s National Optical-Infrared Astronomy Research Laboratory; the Science and Technology Facilities Council of the United Kingdom; the Gordon and Betty Moore Foundation; the Heising-Simons Foundation; the French Alternative Energies and Atomic Energy Commission (CEA); the National Council of Humanities, Science and Technology of Mexico (CONAHCYT); the Ministry of Science and Innovation of Spain (MICINN), and by the DESI Member Institutions: \url{www.desi.lbl.gov/collaborating-institutions}. The DESI collaboration is honored to be permitted to conduct scientific research on I’oligam Du’ag (Kitt Peak), a mountain with particular significance to the Tohono O’odham Nation.
\end{acknowledgments}

%



\software{ 
    \texttt{affine}\footnote{\url{https://github.com/Cosmo-Pop/affine}};
    \texttt{astropy} \citep{astropy13, astropy18, astropy22};
    \texttt{cubehelix} \citep{green11};
    \texttt{flowfusion}\footnote{\url{https://github.com/Cosmo-Pop/flowfusion}};
    \texttt{fsps v3.2} \citep{conroy09, conroy10a, conroy10b};
    \texttt{matplotlib} \citep{hunter07};
    \texttt{numpy} \citep{harris20};
    \texttt{pandas} \citep{mckinney10};
    \texttt{pop-cosmos}\footnote{\url{https://github.com/Cosmo-Pop/pop-cosmos}} \citep{alsing24, thorp25b};
    \texttt{prospector} \citep{johnson21};
    \texttt{python-fsps v0.4.1} \citep{pythonfsps};
    \texttt{scipy} \citep{virtanen20};
    \texttt{sedpy} \citep{sedpy};
    \texttt{speculator}\footnote{\url{https://github.com/Cosmo-Pop/speculator}} \citep{alsing20};
    \texttt{torch} \citep{paszke19};
    \texttt{torchdiffeq} \citep{chen18}.
}
%

%
\appendix
\section{GPU Benchmarks}
\label{sec:bench}
In this Appendix, we provide a brief update on the performance of our inference routines, first benchmarked in \citet{thorp24}. The main computational cost in our MCMC sampling runs is the evaluation of the \texttt{pop-cosmos} prior log probability. This requires a neural ODE to be solved numerically \citep[see][]{song21}, in our case using the \texttt{dopri5} \citep{dormand80} adaptive solver implemented in \texttt{torchdiffeq} \citep{chen18}. 

\begin{figure}
    \centering
    \includegraphics[width=\linewidth]{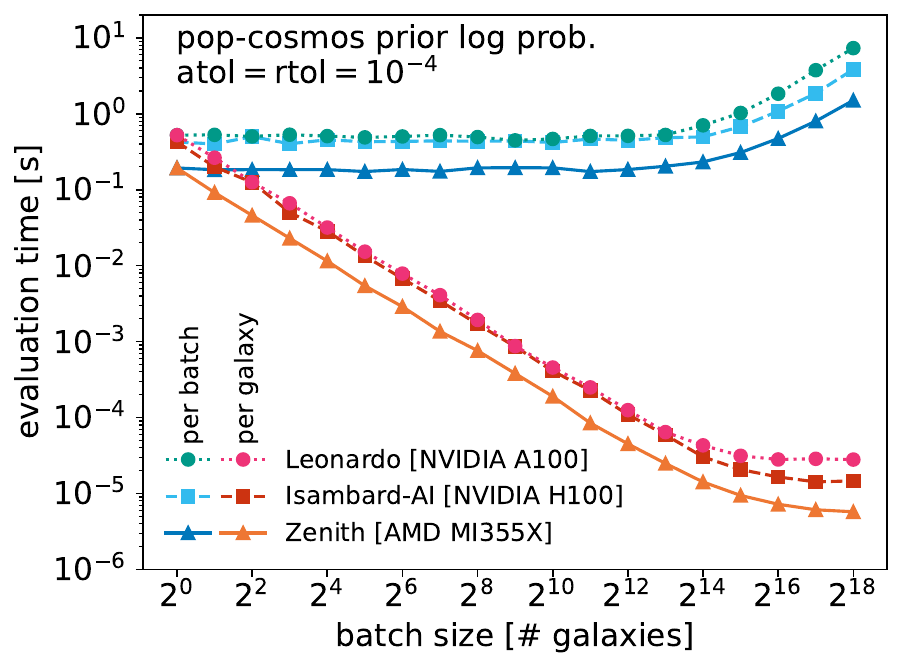}
    \caption{Scaling of the \texttt{pop-cosmos} prior log probability as a function of batch size on the GPU hardware used in this work. Teal/cyan/blue curves show the evaluation time in GPU-sec for the full batch; magenta/red/orange curves show the effective evaluation time per galaxy. Benchmarks are run with $\texttt{atol}=\texttt{rtol}=10^{-4}$ as in \citet{thorp24}; our fiducial tolerance of $10^{-3}$ reduces evaluation time by $\sim\!1.7$--$2.5\times$.}
    \label{fig:log_prob_scaling}
\end{figure}

We profile the log probability evaluation in Figure \ref{fig:log_prob_scaling}, using the solver with absolute and relative error tolerance set to $10^{-4}$ (as used in \citealp{thorp24}). This is a factor of 10 smaller than our fiducial choice of $10^{-3}$ in the main analysis. All benchmarks and aspects of our pipeline use 32-bit floats. 

We perform a sweep over batch sizes---i.e.\ numbers of simultaneous log probability calls---for powers of 2 between $1$ and $262{,}144$. This upper limit is comparable to the number of simultaneous calls being made within a single half-step of our MCMC (where the log probability of $256$ walkers $\times$ $1000$ galaxies is computed for one ensemble). We show in Figure \ref{fig:log_prob_scaling} both the evaluation time for the full batch being vectorized over, as well as the effective time per galaxy (the former quantity divided by the batch size). The performance is greatest on the AMD MI355X GPUs used by Zenith, which are consistently a factor of $\sim\!2.2$--$2.5\times$ faster than Isambard-AI's NVIDIA H100 cards for all batch sizes tested. For batch sizes $\leq8192$, the NVIDIA A100 and H100 show similar performance, with the evaluation times for the latter only improving on the former by a factor of $\sim\!1.1\times$. However, we find that the two NVIDIA cards diverge at larger batch sizes with simultaneous evaluation for $262{,}144$ galaxies costing a factor of $\sim\!2\times$ less on H100 than on A100. For $262{,}144$ galaxies, the per-galaxy cost of the log prior on A100, H100, and MI355X is respectively 28.0, 14.7, and 5.7~\textmu\,s.

\begin{figure}
    \centering
    \includegraphics[width=\linewidth]{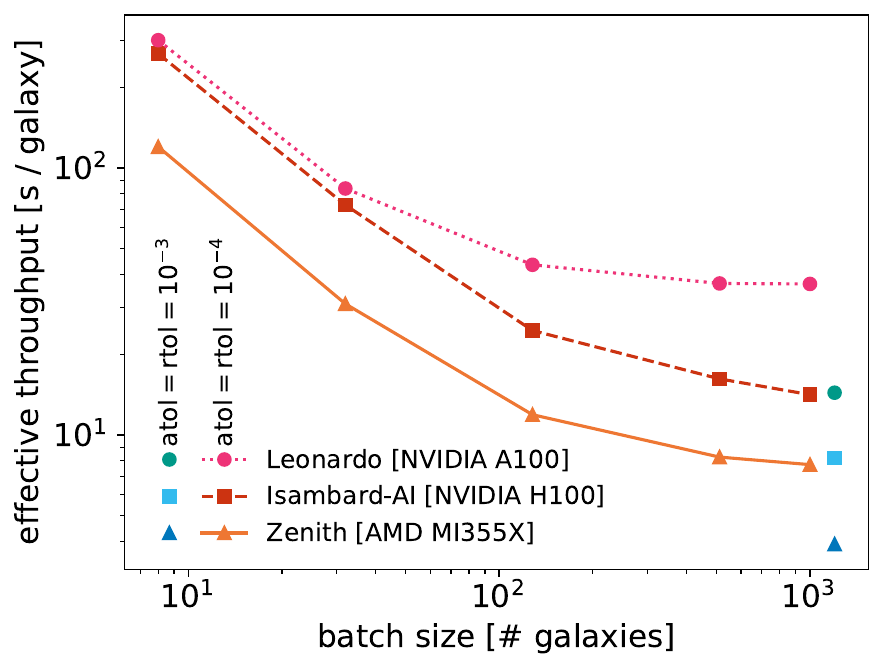}
    \caption{Scaling of our full MCMC pipeline with increasing batch size, expressed as effective throughput (time taken per galaxy to run $2500$ \texttt{affine} iterations with $2\times256$ walkers). Curves indicate throughputs for $\texttt{atol}=\texttt{rtol}=10^{-4}$; throughputs for our fiducial tolerance of $10^{-3}$ with a batch size of 1000 are shown as offset teal/cyan/blue markers.}
    \label{fig:mcmc_scaling}
\end{figure}

In Figure \ref{fig:mcmc_scaling}, we show the scaling of our full MCMC pipeline as a function of batch size. This is the effective time taken per galaxy to complete a full posterior sampling run---2500 iterations of \texttt{affine} using 2 ensembles of 256 walkers each---computed by dividing the wall time by the batch size. As with Figure \ref{fig:log_prob_scaling}, we perform the benchmarks with a smaller ODE error tolerance than our main runs, but in this case we indicate the performance with tolerance of $10^{-3}$ on Figure \ref{fig:mcmc_scaling}. We see that the scaling behavior on H100 and MI355X shows a similar trend, with the per-galaxy MCMC time falling considerably as the batch size is increased, with batch processing of 1000 galaxies (256,000 concurrent log probability calls per move) leading to a factor of $15$--$19\times$ improvement in throughput compared to batches of 8 galaxies. For the A100 GPUs in LEONARDO, the performance is very close to Isambard's H100 GPUs for batch sizes of 8--32 galaxies (2048--8192 concurrent log probability calls per move), but flattens much more quickly for larger batch sizes. This aligns exactly with expectations from Figure \ref{fig:log_prob_scaling}. 

For a batch size of 1000 galaxies, the effective processing time per galaxy with absolute and relative ODE tolerances set to $10^{-3}$ ($10^{-4}$) is 3.9 (7.7), 8.2 (14.2), and 14.4 (36.8)~s respectively on MI355X, H100, and A100. Relaxing the error tolerance from $10^{-4}$ to $10^{-3}$ therefore leads to a time saving ranging between $\sim\!1.7\times$ on H100 and $\sim\!2.5\times$ on A100. To test the effect of solver tolerance, we ran chains on Isambard-AI's H100 GPUs with absolute and relative error bound set to ($10^{-5}$, $10^{-4}$, $10^{-3}$, $10^{-2}$), for 5 batches of 1000 galaxies. Using $10^{-5}$ as reference, we compute the difference in median log probability per galaxy for the more relaxed tolerance relative to this reference. The median difference in log prior relative to the reference for a tolerance of $10^{-3}$ is negligible at $6.313\times10^{-4}$~nats. The range of differences (84th--16th percentile) is $6.183\times10^{-1}$~nats, with the worst case offset having a magnitude of $3.926$~nats. For a tolerance of $10^{-4}$ the median offset and spread are comparable, with a worst case offset of $2.812$~nats across the trials. For the loosest tolerance of $10^{-2}$, the worst case offset rises to $7.625$~nats, and a small bias appears relative to the reference (median error $-2.596\times10^{-1}$~nats). We thus conclude that an absolute and relative tolerance of $10^{-3}$ is the best compromise between performance and accuracy. \citet[their footnote 9]{halder26} also checked this choice at the level of the redshift metrics and found that a switch from $10^{-3}$ to $10^{-5}$ caused almost no change in the metrics.

\section{BPZ Performance on DESI Crossmatch}
\label{sec:bpz}
\begin{figure}
    \centering
    \includegraphics[width=\linewidth]{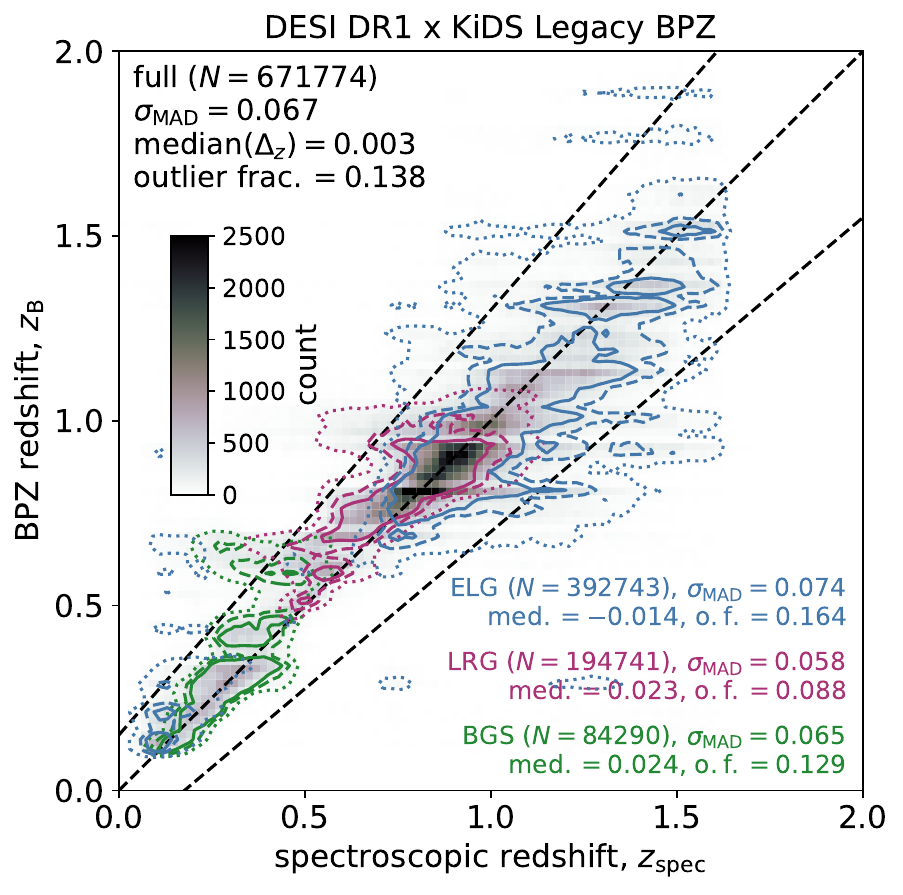}
    \caption{Same as bottom panel of Figure \ref{fig:specz_vs_photoz}, but for \mbox{KiDS}-Legacy's reported BPZ redshifts.}
    \label{fig:specz_vs_bpz}
\end{figure}

In Figure \ref{fig:specz_vs_bpz}, we show the \mbox{KiDS}-Legacy BPZ redshift performance for our DESI crossmatch. The contours here are more approximate, due to the discreteness of the BPZ redshift estimates. Table \ref{tab:metrics} collects all \texttt{pop-cosmos} and BPZ redshift point estimate metrics.

\begin{table}
    \centering
    \caption{Redshift metrics for \texttt{pop-cosmos} and BPZ on \mbox{KiDS}-Legacy crossmatch against DESI DR1. The best performing estimator per row is in \textbf{bold}.}
    \label{tab:metrics}
    \begin{tabular}{lccr}
    \toprule\toprule
    sample & metric & \texttt{pop-cosmos} & BPZ \\
    \midrule
    full & $\sigma_\text{MAD}$ & \textbf{0.051} & 0.067 \\
    & $\text{med}(\Delta_z)$ & 0.015 & \textbf{0.003} \\
    & o.f.\ & \textbf{0.097} & 0.138 \\
    BGS & $\sigma_\text{MAD}$ & \textbf{0.033} & 0.065 \\
    & $\text{med}(\Delta_z)$ & \textbf{0.001} & 0.024 \\
    & o.f.\ & \textbf{0.029} & 0.129 \\
    LRG & $\sigma_\text{MAD}$ & \textbf{0.042} & 0.058 \\
    & $\text{med}(\Delta_z)$ & 0.024 & \textbf{0.023} \\
    & o.f.\ & \textbf{0.008} & 0.088 \\
    ELG & $\sigma_\text{MAD}$ & \textbf{0.068} & 0.074 \\
    & $\text{med}(\Delta_z)$ & \textbf{0.010} & -0.014 \\
    & o.f.\ & \textbf{0.156} & 0.164 \\
    \bottomrule\bottomrule
    \end{tabular}
\end{table}

\section{Comparison to LePhare}
\label{sec:lephare}
\begin{figure}
    \centering
    \includegraphics[width=\linewidth]{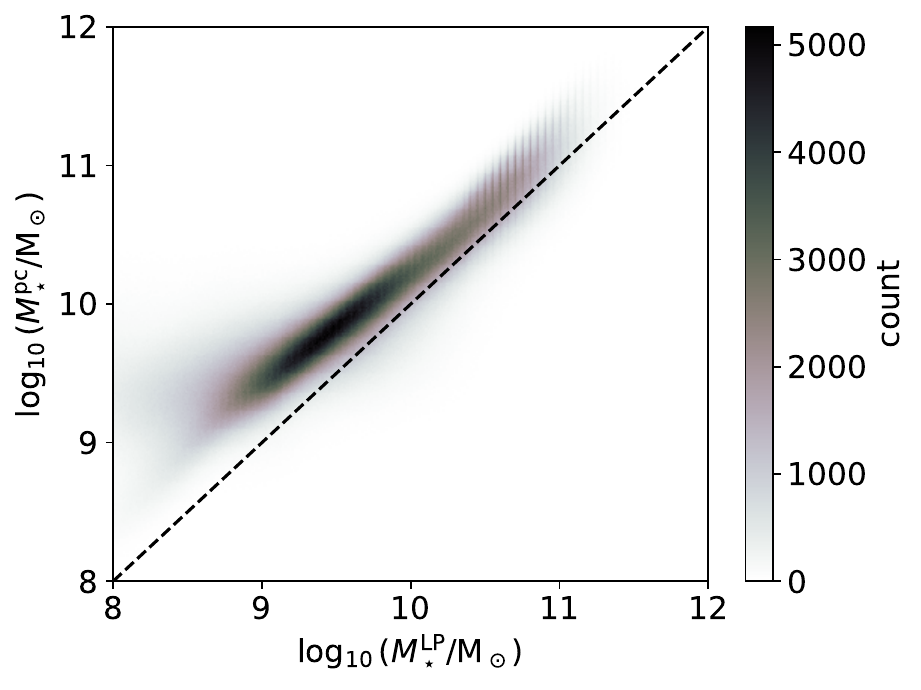}
    \includegraphics[width=\linewidth]{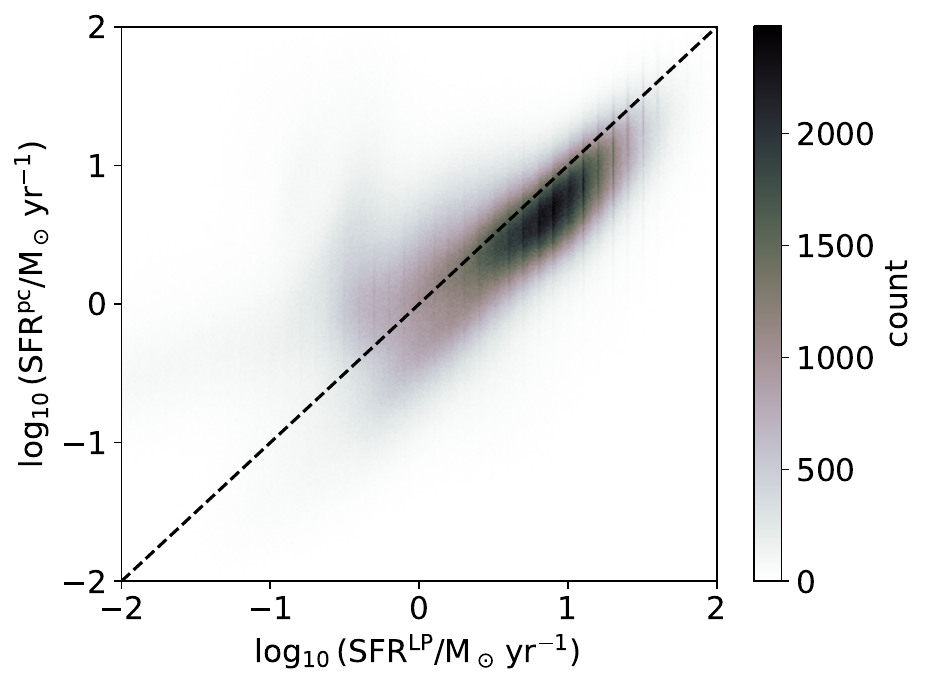}
    \caption{Comparison of stellar mass (upper panel) and SFR (lower panel) estimates for \mbox{KiDS}-Legacy from \texttt{pop-cosmos} ($y$-axis) and \texttt{LePhare} ($x$-axis).}
    \label{fig:lp_pc}
\end{figure}

In this Appendix, we compare our posterior median parameter estimates $\log_{10}(M_\star^\texttt{pc}/\mathrm{M}_\odot)$ and $\log_{10}(\mathrm{SFR}^\texttt{pc}/\mathrm{M}_\odot\,\mathrm{yr}^{-1})$ to estimates from the \texttt{LePhare} template-fitting code \citep{arnouts99, ilbert06, ilbert09} that was run as part of \mbox{KiDS} DR5 \citep{wright24}\footnote{One difference between our posteriors and the \texttt{LePhare} runs is that the \mbox{KiDS} team ran \texttt{LePhare} at fixed redshift $z_B$. The \texttt{LePhare} stellar mass estimates in \citet{wright24} follow the same procedure as \citet{wright19}, including an aperture correction factor equivalent to our own.}. The comparison is shown in Figure \ref{fig:lp_pc}. There is a tight correlation between the stellar masses estimated by the two models, albeit with a small systematic offset---\texttt{pop-cosmos} tends to find higher masses, with a median offset of $\sim\!0.3$~dex. This is a very similar offset to that seen in our earlier work \citep{thorp25b} using the 26-band COSMOS2020 photometry, arising from the inclusion of a non-parametric star formation history (SFH) model in \texttt{pop-cosmos} \citep[see also][]{leja19, lower20}. An offset in SFR is seen in the opposite direction---with \texttt{pop-cosmos} favoring lower SFRs per galaxy---expected due to the differences in assumed SFH \citep{carnall19, leja19_sfh, leja19}.

%
%
\bibliography{main}
\bibliographystyle{aasjournal}
%


\end{document}